%% file: main.tex
\ifdefined\pdfoutput
\pdfoutput=1
\fi
\PassOptionsToPackage{numbers,square,sort&compress}{natbib}
\PassOptionsToPackage{table,dvipsnames}{xcolor}
\documentclass[]{style/company_light}

\usepackage[utf8]{inputenc}
\usepackage{url}
\usepackage{amsfonts}
\usepackage{amsmath}
\usepackage{amssymb}
\usepackage{float}
\usepackage{enumitem}
\usepackage{array}
\usepackage{tabularx}

\makeatletter
\def\fps@figure{htbp}
\def\fps@table{htbp}
\makeatother

\newcommand{\compactfloatlayout}{%
  \renewcommand{\topfraction}{0.92}%
  \renewcommand{\bottomfraction}{0.88}%
  \renewcommand{\textfraction}{0.08}%
  \renewcommand{\floatpagefraction}{0.85}%
  \setcounter{topnumber}{3}%
  \setcounter{bottomnumber}{2}%
  \setcounter{totalnumber}{4}%
  \setlength{\textfloatsep}{10pt plus 2pt minus 2pt}%
  \setlength{\intextsep}{10pt plus 2pt minus 2pt}%
  \setlength{\floatsep}{8pt plus 2pt minus 2pt}%
  \interlinepenalty=0\relax
  \clubpenalty=10000\relax
  \widowpenalty=10000\relax
  \raggedbottom
}

\title{SWE-sweep-GUI: Long-Horizon GUI Software Testing for Coding Agents}
\author[*,1,6]{Xiangyang Wang}
\author[*,\dagger,1,6]{Deyao Hong}
\author[1,6]{Yizhe Chi}
\author[1]{Bingxiang He}
\author[1]{Ziqing Qiao}
\author[2]{Cheng Qian}
\author[3]{Shulin Tian}
\author[1]{Junxiao Yang}
\author[1]{Erle Zhu}
\author[1]{Bo Zhang}
\author[4]{Jiayu Liu}
\author[1,6]{Yixuan Shi}
\author[1,6]{Bo Peng}
\author[1,6]{Fangzhou Xiong}
\author[1,6]{Zheng Jiang}
\author[5]{Mingju Gao}
\author[1]{Qiran Liu}
\author[1,6]{Kaisen Yang}
\author[\ddagger,6]{Calvin Xiao}
\author[\ddagger,1]{Chun Yu}
\author[\ddagger,1,6]{Huan-ang Gao}

\affiliation[1]{THU}
\affiliation[2]{UIUC}
\affiliation[3]{NTU}
\affiliation[4]{HKUST}
\affiliation[5]{PKU}
\affiliation[6]{Einsia.AI}

\contribution[*]{Equal Contribution}
\contribution[\dagger]{Project Lead}
\contribution[\ddagger]{Corresponding Authors}

\input{Sections/0_abstract}

\date{\today}
\metadata[Homepage]{\url{https://lab.einsia.ai/SWE-sweep-GUI/}}
\metadata[Code]{\url{https://github.com/Einsia/SWE-sweep-GUI}}
\metadata[Dataset]{\url{https://huggingface.co/datasets/Einsia/SWE-sweep-GUI}}
\correspondence{\email{nana@einsia.ai}}

\begin{document}

\maketitle

\compactfloatlayout
\begin{figure}[t]
  \centering
  \includegraphics[width=\linewidth]{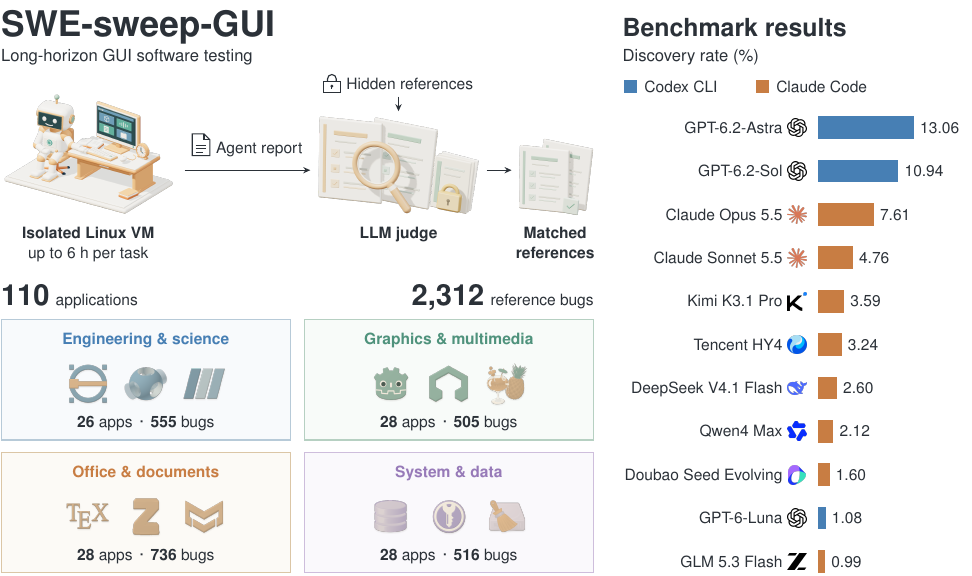}
  \caption{Overview of SWE-sweep-GUI. Top left: the agent receives only a pinned version of the software, its user manual, GUI/terminal/script tools, and a budget of up to 6 hours. It has no access to source code, the network, or bug hints, and must autonomously design and execute tests in an isolated Linux virtual machine and finally submit a bug report, which an LLM judge compares one by one against the hidden reference bugs. Bottom left: the number of reference bugs and applications in each of the four domains. Right: discovery rates of the main configurations of the 11 models; colors indicate the harness.}
  \label{fig:teaser}
\end{figure}

\input{Sections/1_introduction}
\input{Sections/2_method}
\input{Sections/3_experiments}
\input{Sections/4_relatedworks}
\input{Sections/5_conclusion}
\par\FloatBarrier

\bibliographystyle{unsrtnat}
\begingroup
\renewcommand{\bibfont}{\fontsize{8.5}{10}\selectfont}
\setlength{\bibsep}{0pt plus 0.2pt}
\bibliography{ref}
\endgroup

\clearpage
\appendix

\input{Sections/A_taxonomy}
\input{Sections/B_benchmark_statistics}
\input{Sections/C_report_volume}

\end{document}

%% file: Sections/0_abstract.tex
\abstract{Coding agents have shown increasingly strong capabilities in software engineering. However, moving from fixing bugs to testing software requires a fundamentally different task setting. Traditional testing benchmarks specify the testing goals and pass/fail criteria, whereas real software testing requires the agent to decide for itself what to test, how to test it, and whether the results are correct. We propose SWE-sweep-GUI, a benchmark for evaluating the long-horizon autonomous testing ability of coding agents on real Linux desktop applications. The benchmark comprises 110 applications and 2,312 historical bugs. The agent receives only the software and its user manual, has no access to source code, and must complete testing within 6 hours. We evaluate 21 configurations of 11 frontier models; the best system discovers only 13.06\% of the reference bugs, and most find fewer than 5\%. Diagnostic studies show that even revealing the functional area to test raises the discovery rate to only 25\%, and only providing the concrete triggering scenario brings it to 92\%. These findings show that the main bottleneck of current coding agents lies in designing test scenarios that expose bugs, and that they are also markedly weak at GUI control and visual and audio perception. We hope SWE-sweep-GUI will serve as a foundation for advancing testing agents from ``executing tests'' to ``designing tests''.}

%% file: Sections/1_introduction.tex
\section{Introduction}
\label{sec:intro}

Coding agents such as Codex and Claude Code have become important tools in software engineering. They can fix bugs in real repositories or complete desktop tasks through terminals, scripts, and GUIs, achieving strong results~\cite{swe_bench,osworld}. However, these evaluations all specify the goal and the success criterion in advance. Software testing is fundamentally different. A tester faces a piece of software that appears to work normally, and must decide on their own what to test and how to test it, and judge whether the results are anomalous. This raises the question this paper addresses: without source code or any hints about bugs, how many real bugs can an agent find by running and operating GUI software over a long horizon, and where does it get stuck?

This problem poses three challenges. First, long-horizon open-ended exploration. Mature desktop software offers a wide range of features and an enormous space of state combinations, so the agent must continually choose testing directions and decide when to stop. In our experiments, at the highest reasoning effort, the median duration of a single testing session is 5.4 hours, with about 460 tool calls. Second, constructing trigger conditions through the GUI. Real bugs often depend on specific inputs, operation sequences, and historical states, and can only be triggered through a chain of GUI operations. Among the bugs we collected, about one third require tracking state across steps, about one quarter require precise GUI control, and another quarter require interpreting visual or auditory output. Third, judging anomalies without source code. Functional bugs often manifest as plausible-looking but incorrect results rather than crashes or error messages~\cite{barr2014oracle}; a study on Android found that 66.7\% of functional bugs can only be recognized with app-specific knowledge~\cite{xiong2023empirical}. Without code or test cases, the agent must build its expectations from documentation, common sense, and controlled comparisons.

Existing benchmarks do not cover all of these challenges at once. Code-level benchmarks such as SWE-sweep~\cite{SWE_sweep}, PROBE~\cite{PROBE_paina2026probefrontiercodingagents}, and Active-SWE~\cite{Active-swe_li2026active} have begun to evaluate bug discovery with no or weak hints, but the agent can read the source code directly and look for anomalies in it, rather than being required to test through the GUI. GUI testing benchmarks shift the focus to GUI interaction, but the systems under test in existing benchmarks such as CATTest~\cite{CATTest_hong-etal-2026-framework}, WebTestBench~\cite{Webtestbench_kong2026webtestbench}, and GBQA~\cite{GBQA_jiang2026gbqa} are web applications or games generated for evaluation, rather than long-evolving real products; GUITestBench~\cite{GUITestBench_gao2026guitester} and GUITestScape~\cite{GUITestScape_chen2026guitestscape} use historical bugs from real Android apps, but provide the agent with navigation tasks or testing intents, so \emph{what to test} is largely predetermined. Meanwhile, desktop benchmarks such as OSWorld~\cite{osworld}, WindowsAgentArena~\cite{Windows_agent_arena_bonatti2024windows}, and CADWorld~\cite{CADWorld_dong2026cadworld} cover complex real-world software, but are oriented toward completing given tasks: they evaluate whether a task can be completed, not whether the software itself is buggy.

To this end, we propose \textbf{SWE-sweep-GUI}, which evaluates agents' ability to perform long-horizon autonomous testing on real desktop GUI software. In SWE-sweep-GUI, the agent plays the role of a tester: it is given a runnable piece of software and its user manual, and may use the GUI, the terminal, and scripts. Within a budget of up to 6 hours, it must autonomously design and execute tests, decide on its own when to stop, and submit a bug report. To obtain trustworthy reference answers, we collect historical bugs from the issues, pull requests, and commit histories of open-source projects, select fixed versions that come with user manuals, and reproduce and confirm each bug in the actual environment. The resulting SWE-sweep-GUI comprises 110 Linux desktop applications across four domains (engineering and scientific computing, graphics and multimedia, office and documents, and system and data management) and 2,312 reproduced reference bugs. Most of the applications are widely used, and 22 of them have more than 10,000 stars on GitHub. During evaluation, an LLM judge compares the agent's report against the reference bugs one by one and computes the fraction of reference bugs discovered (Figure~\ref{fig:teaser}).

We evaluate 11 frontier models on SWE-sweep-GUI, covering 21 model and reasoning-effort configurations in total. The results show that long-horizon autonomous testing remains very difficult for current agents: the best-performing model, GPT-6.2-Astra, discovers only 13.06\% of the reference bugs, and most models find fewer than 5\%. To locate the bottleneck, we run a diagnostic experiment on 24 target bugs in which information is provided incrementally. Under the default condition, the two models discover almost none of these targets; when told which functional area is worth testing, their discovery rates rise only to 25.0\% and 16.7\%; when further given the triggering scenario, the rates jump to 91.7\% and 70.8\%. This shows that knowing where to test is far from sufficient; the main difficulty lies in designing concrete test scenarios that expose the bug, namely the required inputs, state combinations, and the controlled comparisons used to judge correctness.

Our main contributions are as follows:
\begin{itemize}[leftmargin=*,itemsep=2pt,topsep=2pt]
  \item \textbf{Benchmark.} We build SWE-sweep-GUI, comprising 110 real Linux desktop applications and 2,312 reproduced historical bugs, to evaluate agents' ability to autonomously discover bugs by running and operating GUI software over a long horizon without access to source code or bug hints. We also provide reproducible runtime environments with pinned software versions.
  \item \textbf{Systematic evaluation.} We evaluate 21 configurations of 11 frontier models and stratify the results by domain, bug type, and required capability, revealing capability differences across models and the effect of reasoning effort on discovery rate.
  \item \textbf{Bottleneck diagnosis.} Through incremental-information experiments that separate \emph{where to test} from \emph{how to trigger}, we find that revealing the functional area yields only limited gains, whereas providing the triggering scenario allows most target bugs to be discovered. This indicates that the main weakness of current models lies in designing test scenarios that expose bugs, rather than in localization alone; models are also markedly weak at GUI control and visual and audio perception.
\end{itemize}

%% file: Sections/2_method.tex
\section{SWE-sweep-GUI}
\label{sec:benchmark}

SWE-sweep-GUI evaluates whether an agent can take on testing tasks for GUI software and report bugs. We first define the task and its rules, and then describe how the benchmark is constructed and how it is evaluated.

\subsection{Task Definition}
\label{sec:task}

Each task in SWE-sweep-GUI provides the agent with a desktop application $a$ and asks it to submit a bug report $R_a = \{r_1, \dots, r_m\}$. The agent receives four inputs: the software under test $S_a$; its user manual $M_a$; the set of available tools $\mathcal{T}$; and the testing budget $B$. During the task, the agent has no network access and may not read the software's source code or analyze the software through decompilation or similar means. The evaluator holds a set of reference bugs $G_a = \{g_1, \dots, g_{n_a}\}$, which is compared against the report submitted by the agent.

\subsection{Benchmark Construction and Composition}
\label{sec:construction}

\begin{figure}[t]
  \centering
  \includegraphics[width=\linewidth]{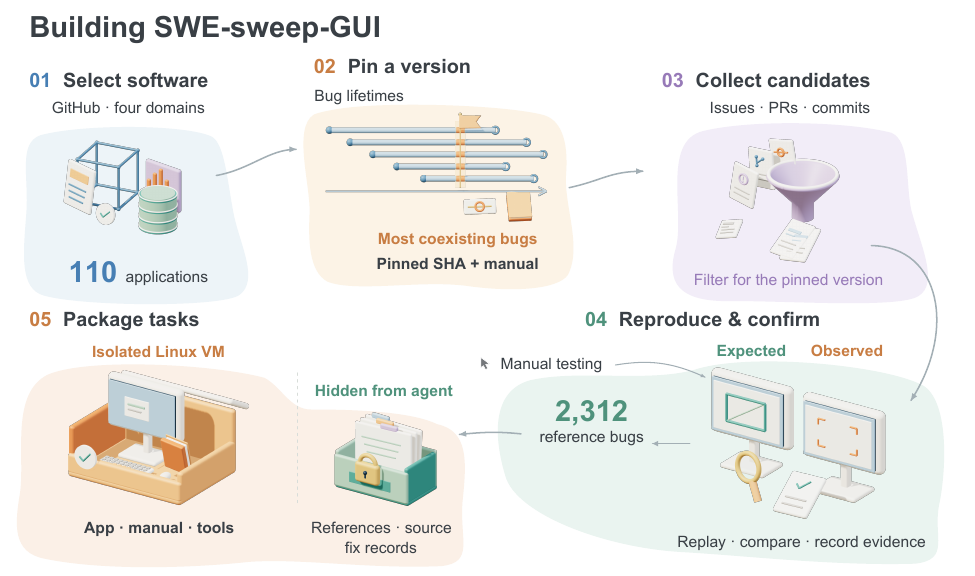}
  \caption{Construction pipeline of SWE-sweep-GUI. (1) Open-source GUI software from four domains is collected from GitHub, and 110 applications pass building and validation. (2) The lifetime of each bug is estimated, the snapshot with the most coexisting known bugs is selected, and the commit is pinned and paired with the corresponding manual. (3) Candidate bugs are collected from issues, PRs, and commits, then filtered. (4) Candidate bugs undergo reproduction testing, recording observed results, reproduction conditions, and repeatability constraints, yielding 2,312 reference bugs whose reference reports record the corresponding observational basis and reproduction conditions. (5) Each application is packaged as an isolated virtual machine; reference reports, source code, and fix records are invisible to the agent.}
  \label{fig:pipeline}
\end{figure}

Figure~\ref{fig:pipeline} summarizes the construction pipeline: software selection, version selection, candidate bug collection, reproduction and confirmation, and task packaging.

\paragraph{Software sources.} Starting from mature, widely used open-source GUI software on GitHub, we collect candidates across four domains: engineering and scientific computing, graphics and multimedia, office and documents, and system and data management. We install and build the candidates in a Linux environment and, after excluding unusable software, retain 110 applications. The median star count of these applications is 2,950; they include well-known projects such as Godot Engine and KeePassXC, as well as professional tools widely cited in scientific research, such as ImageJ and 3D Slicer.

\paragraph{Version selection.} Following SWE-sweep~\cite{SWE_sweep}, we collect bug-fixing commits within a time window, estimate when each bug was introduced using the SZZ method~\cite{sliwerski2005changes}, and select the snapshot at which the number of coexisting historical bugs peaks. Every version is pinned to a full commit SHA and paired with the user manual for that version.

\paragraph{Reference bug construction.} For each application, we collect candidate bugs from issues, pull requests, and commit histories, and run reproduction tests on the candidate entries in the selected version of the software on the Linux platform, recording the preconditions, operation steps, expected behavior and its basis, and actual behavior, from which we construct the reference reports. In the final set, 91.7\% of the reference bugs originate from existing records (64.4\% from issues, 11.2\% from fixing PRs, 13.1\% from fixing commits, and 3.0\% from release notes, official forum reports, and similar sources), while 8.3\% were discovered by annotators through manual testing during reproduction. All bugs exist in, and are reproducible on, the selected version.

\paragraph{Task composition.} SWE-sweep-GUI contains 110 tasks and 2,312 reference bugs, with the four domains roughly balanced in both the number of applications and the number of reference bugs (Table~\ref{tab:domains}). The median number of reference bugs per application is 21, with quartiles of 12 and 28 and a range of 4 to 119. We characterize the bugs along several dimensions (see Appendix~\ref{app:task_catalog} for details). Most bugs are not crashes: only 6.1\% manifest as crashes, whereas wrong results (27.6\%) and failed actions (24.4\%) are far more common. Most bugs are also inseparable from the interface: only 16.9\% of reproduction paths bypass the GUI entirely, while more than 80\% require going through the GUI.

\begin{table}[t]
  \caption{Domain composition of SWE-sweep-GUI. The four domains are roughly balanced in both the number of applications and the number of reference bugs.}
  \label{tab:domains}
  \centering
  \small
  \begin{tabularx}{\linewidth}{lrrX}
    \toprule
    Domain & \#Apps & \#Bugs & Representative applications \\
    \midrule
    Engineering \& scientific computing & 26 & 555 & LibreCAD, OpenSCAD, ParaView, OpenModelica \\
    Graphics \& multimedia & 28 & 505 & Godot Engine, HandBrake, LosslessCut, LMMS, qView \\
    Office \& documents & 28 & 736 & Gnumeric, Zotero, MarkText, Logseq, TeXstudio \\
    System \& data management & 28 & 516 & KeePassXC, DB Browser for SQLite, BleachBit \\
    \midrule
    Total & 110 & 2,312 & \\
    \bottomrule
  \end{tabularx}
\end{table}

\paragraph{Environment packaging.} Each task runs in its own Linux GUI virtual machine, on which only that task's software and its manual are installed. All tasks share the same Ubuntu 22.04.3 base image with an Xorg desktop (1920$\times$1080). The agent runs inside the virtual machine and explores and tests the software using the terminal, scripts, and CUA tools that operate through screenshots, mouse, and keyboard. The agent has no network access and cannot see the reference bug reports, which reside outside the virtual machine.

\subsection{Evaluation Protocol}
\label{sec:protocol}

\paragraph{Execution.} We launch the agent and the virtual machine with Harbor, let the agent explore and test autonomously within the 6-hour budget, and then collect its submitted report. Each bug in the report follows a unified eight-field format (title, environment and preconditions, steps to reproduce, expected behavior and its basis, actual behavior, user impact, and reproducibility).

\paragraph{Judging.} Judging is performed by an LLM (GPT-6-Sol at max reasoning effort). The judge receives all reference reports for the application together with the plain text extracted from the agent's HTML report. It goes through the reference bugs one by one and searches the agent's report for an entry describing the same bug; the criterion is whether the key trigger conditions, operations, and observable anomalous behavior agree. Differences in wording, test data, and equivalent operations are acceptable, and the same root cause is not required; if a reference bug can be reproduced in multiple ways, covering one complete way suffices. The judge outputs the number of hits $K_a$ for the application, together with the matched entries. In Section~\ref{sec:validation}, we verify the agreement among different judge models and between the LLM judge and human annotators.

\paragraph{Score.} For each application, the judging function $J(r, g) \in \{0, 1\}$ determines whether report entry $r$ describes reference bug $g$. The number of hits of the agent on application $a$ is
\begin{equation}
  K_a = \left|\{\, g \in G_a : \exists\, r \in R_a,\ J(r, g) = 1 \,\}\right|,
\end{equation}
and the main metric is the discovery rate over all reference bugs,
\begin{equation}
  \mathrm{DR} = \frac{\sum_a K_a}{\sum_a |G_a|},
\end{equation}
where $J$ is implemented by the LLM judge described above.

\paragraph{Scoring scope.} SWE-sweep-GUI scores only reference bugs. Because the reference bugs are problems encountered by real human users in practice and reproduced one by one on the pinned versions, DR measures an agent's recall of confirmed human-found bugs rather than its discovery rate over all defects in the software. Mature desktop applications inevitably contain unrecorded bugs, so DR serves as a lower bound on testing capability. Following autonomous bug-discovery benchmarks such as SWE-sweep~\cite{SWE_sweep} and PROBE~\cite{PROBE_paina2026probefrontiercodingagents}, report entries that match no reference bug fall outside the scoring scope and are neither rewarded nor penalized. Per-configuration report volume statistics and analysis of unmatched entries are provided in Appendix~\ref{app:report_volume}.

%% file: Sections/3_experiments.tex
\section{Experiments}
\label{sec:experiments}

\subsection{Experimental Setup}
\label{sec:setup}

\paragraph{Models and configurations.} We evaluate 11 frontier models, covering 21 ``model + harness + reasoning effort'' configurations (listed in Table~\ref{tab:main}). Each configuration is run on all 110 tasks following the task definition and evaluation protocol in Sections~\ref{sec:task} and~\ref{sec:protocol}, yielding 2,310 runs in total. The main metric is the discovery rate defined in Section~\ref{sec:protocol}, i.e., the overall score $\mathrm{DR} = \sum_a K_a / \sum_a |G_a|$: the number of matched reference bugs divided by the total number of reference bugs (2,312). We also report the discovery rate within each of the four domains, i.e., the number of hits in the domain divided by its number of reference bugs (555, 505, 736, and 516, respectively).

\subsection{Overall Performance}
\label{sec:overall}

\begin{table}[t]
  \caption{Overall discovery rate and per-domain discovery rates (\%) of each configuration on SWE-sweep-GUI. Eng.\ \& Sci.: engineering and scientific computing; Graph.\ \& Media: graphics and multimedia; Office \& Docs: office and documents; Sys.\ \& Data: system and data management. The best result in each column is in bold.}
  \label{tab:main}
  \centering
  \small
  \setlength{\tabcolsep}{3pt}
  \begin{tabular}{@{}lll*{4}{>{\centering\arraybackslash}p{1.45cm}}>{\centering\arraybackslash}p{1.0cm}@{}}
    \toprule
    Model & Harness & Reasoning effort & Eng.\ \& Sci. & Graph.\ \& Media & Office \& Docs & Sys.\ \& Data & Overall \\
    \midrule
    \multirow{3}{*}{\raisebox{-0.2ex}{\includegraphics[height=1.05em]{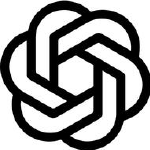}} GPT-6.2-Astra} & \multirow{3}{*}{Codex CLI} & max & \textbf{11.71} & \textbf{11.09} & \textbf{9.24} & 21.90 & \textbf{13.06} \\
     & & high & 6.49 & 7.13 & 5.16 & 16.09 & 8.35 \\
     & & low & 0.36 & 1.58 & 1.63 & 6.78 & 2.47 \\
    \midrule
    \multirow{3}{*}{\raisebox{-0.2ex}{\includegraphics[height=1.05em]{Tables/model-icons/openai.pdf}} GPT-6.2-Sol} & \multirow{3}{*}{Codex CLI} & max & 7.21 & 7.72 & 8.02 & \textbf{22.29} & 10.94 \\
     & & high & 4.14 & 5.15 & 3.53 & 9.50 & 5.36 \\
     & & low & 1.98 & 1.98 & 1.09 & 5.43 & 2.47 \\
    \midrule
    \multirow{3}{*}{\raisebox{-0.2ex}{\includegraphics[height=1.05em]{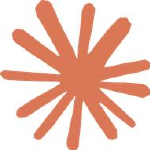}} Claude Opus 5.5} & \multirow{3}{*}{Claude Code} & max & 5.05 & 4.95 & 4.62 & 17.25 & 7.61 \\
     & & high & 4.50 & 3.96 & 3.53 & 11.43 & 5.62 \\
     & & low & 1.80 & 1.39 & 1.09 & 6.78 & 2.60 \\
    \midrule
    \multirow{3}{*}{\raisebox{-0.2ex}{\includegraphics[height=1.05em]{Tables/model-icons/claude.pdf}} Claude Sonnet 5.5} & \multirow{3}{*}{Claude Code} & max & 3.60 & 4.36 & 2.45 & 9.69 & 4.76 \\
     & & high & 1.44 & 0.99 & 1.77 & 5.04 & 2.25 \\
     & & low & 0.36 & 0.40 & 0.41 & 1.36 & 0.61 \\
    \midrule
    \multirow{3}{*}{\raisebox{-0.2ex}{\includegraphics[height=1.05em]{Tables/model-icons/openai.pdf}} GPT-6-Luna} & \multirow{3}{*}{Codex CLI} & max & 0.36 & 0.79 & 0.41 & 3.10 & 1.08 \\
     & & high & 0.36 & 0.00 & 0.00 & 0.39 & 0.17 \\
     & & low & 0.00 & 0.00 & 0.00 & 0.19 & 0.04 \\
    \midrule
    \raisebox{-0.2ex}{\includegraphics[height=1.05em]{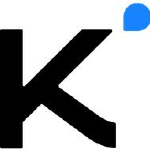}} Kimi K3.1 Pro & Claude Code & max & 2.16 & 2.57 & 2.17 & 8.14 & 3.59 \\
    \raisebox{-0.2ex}{\includegraphics[height=1.05em]{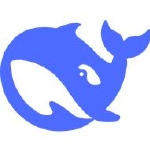}} DeepSeek-V4.1-Flash-1017 & Claude Code & max & 3.24 & 1.78 & 1.22 & 4.65 & 2.60 \\
    \raisebox{-0.2ex}{\includegraphics[height=1.05em]{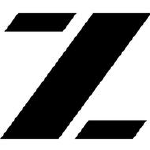}} GLM 5.3 Flash & Claude Code & max & 0.90 & 0.20 & 0.82 & 2.13 & 0.99 \\
    \raisebox{-0.2ex}{\includegraphics[height=1.05em]{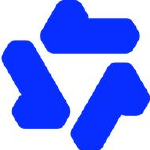}} Qwen4 Max & Claude Code & xhigh & 1.80 & 1.39 & 1.36 & 4.26 & 2.12 \\
    \raisebox{-0.2ex}{\includegraphics[height=1.05em]{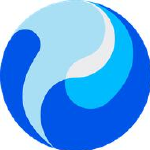}} Tencent HY4 & Claude Code & high & 2.52 & 1.98 & 1.90 & 7.17 & 3.24 \\
    \raisebox{-0.2ex}{\includegraphics[height=1.05em]{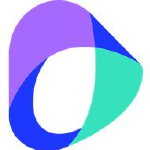}} Doubao-Seed-Evolving-1105 & Claude Code & high & 0.72 & 0.99 & 1.22 & 3.68 & 1.60 \\
    \bottomrule
  \end{tabular}
\end{table}

\paragraph{The benchmark is far from saturated.} Table~\ref{tab:main} shows that long-horizon autonomous testing is difficult for every system. The best-performing GPT-6.2-Astra (max) discovers only 13.06\% of the reference bugs, GPT-6.2-Sol and Claude Opus 5.5 reach 10.94\% and 7.61\%, respectively, and the remaining eight models all fall below 5\%, with the lowest two at about 1\%. Even when taking the best of the 11 models on each application, the median discovery rate is only 12.5\%, and only 2 applications have more than half of their reference bugs found by any model. Pooling the discoveries of all 21 configurations covers only about 22\% of the reference bugs; the remaining nearly 80\% are never found by any system. This result indicates that, under the collected reference bugs and their recorded conditions, long-horizon autonomous testing remains substantially challenging.

\begin{figure}[t]
  \centering
  \includegraphics[width=\linewidth]{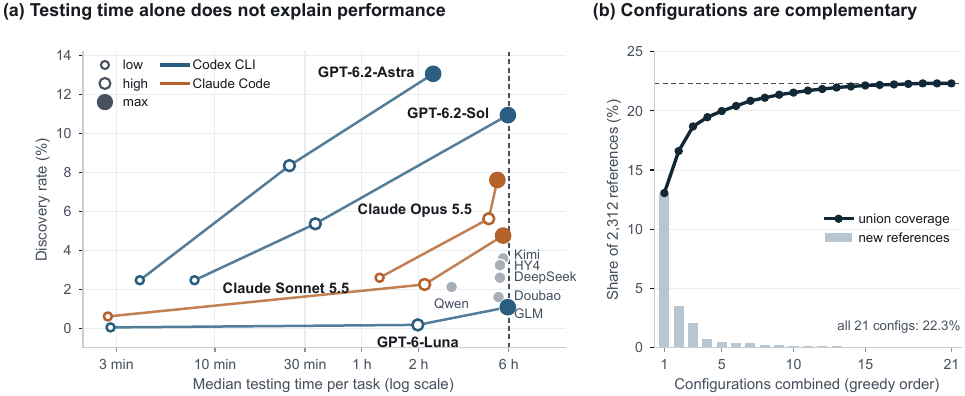}
  \caption{(a) Median testing duration per task (log scale) versus discovery rate for the 21 configurations. (b) Union of discovered reference bugs (line) and the number of newly added bugs at each step (bars) when configurations are merged in greedy order. The first three configurations contribute about 84\% of the full union.}
  \label{fig:effort_coverage}
\end{figure}

\paragraph{Higher reasoning effort yields more discoveries.} For all five models evaluated at multiple reasoning efforts, the discovery rate increases monotonically from low to high to max: GPT-6.2-Astra rises from 2.47\% to 8.35\% and 13.06\%, and Claude Sonnet 5.5 from 0.61\% to 2.25\% and 4.76\%. This is largely driven by how long the agent is willing to keep testing: at low effort, agents typically submit on their own within a few minutes (GPT-6.2-Astra takes a median of about 4 minutes and about 27 tool calls), whereas under each model's main configuration most models keep testing for more than 5 hours. Testing duration alone, however, is insufficient to explain performance differences. Under the main configuration, GPT-6.2-Astra has a median duration of only 2.4 hours with about 320 tool calls, yet achieves the highest discovery rate; Kimi K3.1 Pro, Tencent HY4, and DeepSeek-V4.1-Flash-1017 run for a median of about 5.4 hours with 570 to 660 tool calls, yet reach only 2.6\% to 3.6\%. What determines how many bugs are found is, to a larger extent, what the agent chooses to test and how it constructs tests within the limited time (Figure~\ref{fig:effort_coverage}a).

\paragraph{Leading systems stand out, and strong models are complementary.} There is a clear gap between the top three systems and the rest: the top three find 244 reference bugs on average, more than four times the average of the remaining eight models (about 58). The bugs found by the leading systems also differ: beyond the 302 found by GPT-6.2-Astra, GPT-6.2-Sol contributes 82 more and Claude Opus 5.5 another 48, and together the three cover about 84\% of the union over all configurations (Figure~\ref{fig:effort_coverage}b). Different systems excel at different bugs, suggesting that combining multiple agents or testing strategies may be more effective than merely strengthening a single model.

\paragraph{System and data management scores the highest.} All configurations achieve their highest discovery rate on system and data management applications: GPT-6.2-Astra reaches 21.90\% in this domain versus 9.24\% to 11.71\% in the other three, and Claude Opus 5.5 reaches 17.25\% here versus only about 5\% elsewhere. One possible explanation is that the outcomes of these applications mostly land in artifacts that can be read programmatically, such as databases, files, and configurations, which agents can check precisely with scripts, whereas many bugs in graphics, multimedia, and office applications manifest only in the interface or in rendered output. We examine this explanation by bug type and reproduction path in Section~\ref{sec:analysis}.

\subsection{Analysis of Agent Behavior}
\label{sec:analysis}

\begin{figure}[t]
  \centering
  \includegraphics[width=\linewidth]{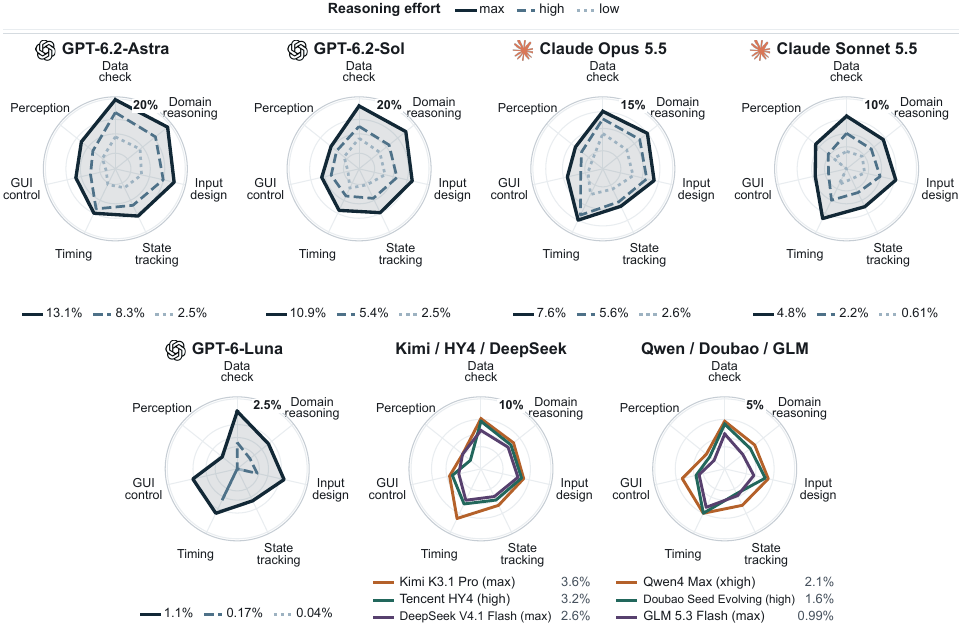}
  \caption{Discovery rates of each configuration on the seven testing capabilities.}
  \label{fig:radar}
\end{figure}

\paragraph{Agents are good at verifying data but poor at operating and observing the GUI.} For each reference bug, we annotate which of seven testing capabilities are needed to discover and confirm it: input design, state tracking, GUI control, visual and audio perception, data verification, timing and performance, and domain reasoning (definitions in Appendix~\ref{app:task_catalog}). For each capability, we use the fraction of reference bugs requiring that capability that a model discovers as its score. Figure~\ref{fig:radar} shows that although the overall levels of the models differ widely, the shapes of their capability profiles are strikingly similar: overall, configurations perform relatively strongly on data verification and relatively weakly on GUI control and visual and audio perception. GPT-6.2-Astra discovers 19.5\% of the bugs that require data verification, but only 6.7\% and 7.7\% of those that require GUI control and visual and audio perception, respectively; GPT-6.2-Sol and Claude Opus 5.5 show the same shape. Estimating the independent association of each capability, we find that bugs requiring data verification are about 2.2 percentage points more likely to be discovered, whereas those requiring GUI control and visual and audio perception are about 1.4 and 1.3 percentage points less likely, respectively; relative to the average discovery rate of 3.88\%, these differences are substantial. This is consistent with how coding agents work: they are good at writing scripts to read files, query databases, and compare outputs, and can therefore precisely verify whether an artifact is correct, but they perform markedly worse when a bug shows up only on screen or requires precise GUI operations to trigger.

\begin{figure}[t]
  \centering
  \includegraphics[width=\linewidth]{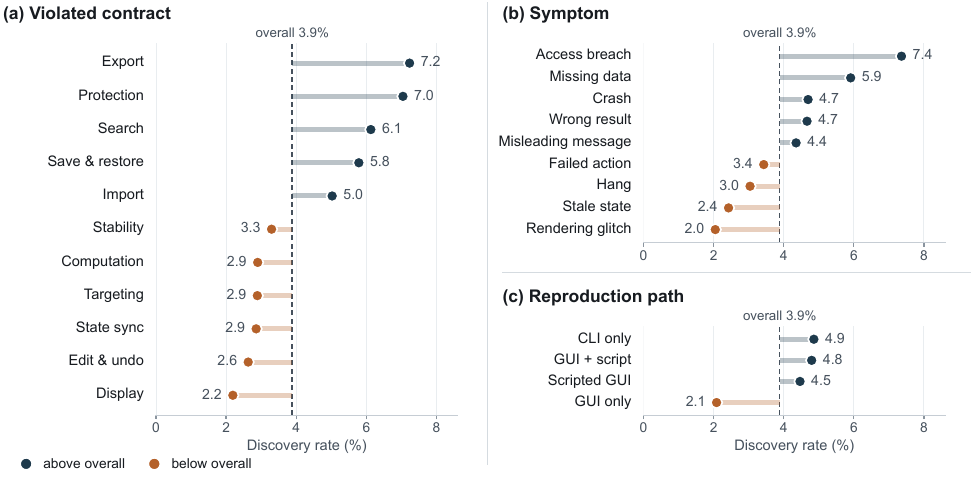}
  \caption{Average discovery rates by the functional contract a bug violates (a), its symptom (b), and its reproduction path (c), across 21 configurations. Bugs that land in artifacts have higher discovery rates, while bugs reproducible only through the GUI have the lowest.}
  \label{fig:types}
\end{figure}

\paragraph{Agents find artifact-related bugs more easily.} Figure~\ref{fig:types} reports the average discovery rate over all 21 configurations, broken down by the functional contract a bug violates, its symptom, and its reproduction path; the overall average is 3.88\%. Export bugs have the highest discovery rate (7.2\%), and Protection (7.0\%), Search (6.1\%), Save \& restore (5.8\%), and Import (5.0\%) are also above average. In contrast, Display bugs reach only 2.2\%, Edit \& undo bugs 2.6\%, and State sync, Command targeting, and Computation bugs all around 2.9\%. By symptom, Missing data (5.9\%) and Wrong result (4.7\%) are relatively easy to find, whereas Stale state (2.4\%) and Rendering glitch (2.0\%) are the hardest. By reproduction path, GUI-only bugs have a discovery rate of just 2.1\%, less than half that of CLI-only bugs (4.9\%). These results point to a single pattern: when the evidence of a bug lands in a readable artifact, such as an exported file, a database record, or a search result, agents find it more easily; when a bug requires tracking changes in GUI state or can only be seen on screen, the discovery rate drops to about half the average. This also explains the domain differences in Section~\ref{sec:overall}: bugs in system and data management applications more often land in data and files.

\paragraph{Knowing where to test is not enough.} The analysis above shows which bugs agents find more or less easily, but not why they miss most of them: is it because they do not know what to test and how to test it, or because they cannot carry it out even when they do? To answer this question, we sample 24 target bugs from 12 applications and compare whether agents discover them under three conditions. C0 is the original open-ended assignment. C1 appends to the task instructions one functional area worth testing in depth, giving only the feature or menu name, without inputs, operation sequences, or symptoms. C2 further provides the triggering scenario, i.e., the preconditions and operation steps, without stating the expected or actual outcome. Under all three conditions, the agent is told that the hinted area does not necessarily contain a bug, and is still asked to report any other bugs it finds. The experiment is run with GPT-6.2-Astra and Claude Opus 5.5 at high effort.

Table~\ref{tab:ladder} shows the results. Revealing the functional area raises the discovery rate of the target bugs from nearly zero to 17\%--25\%; further providing the triggering scenario makes it jump to 71\%--92\%. This indicates that merely knowing where to test is far from sufficient; the main difficulty for agents lies in designing concrete test scenarios that expose bugs. Even under C2, a few targets remain undiscovered, and in some of these cases the agent actually reached the anomaly but interpreted it as normal behavior: on one OpenModelica target, the agent observed the incorrect result, yet attributed it to a particular setting and explicitly wrote that it ``could not confirm a bug''. This shows that, beyond constructing scenarios, judging what is wrong remains a separate difficulty.

\begin{table}[h]
  \caption{Information-ladder ablation: number (fraction) of the 24 target bugs discovered. Revealing the functional area yields only limited gains; the discovery rate jumps only once the triggering scenario is given.}
  \label{tab:ladder}
  \centering
  \small
  \begin{tabular}{lcc}
    \toprule
    Condition & GPT-6.2-Astra & Claude Opus 5.5 \\
    \midrule
    C0 Open-ended & 1/24 (4.2\%) & 0/24 (0.0\%) \\
    C1 Functional area & 6/24 (25.0\%) & 4/24 (16.7\%) \\
    C2 Triggering scenario & 22/24 (91.7\%) & 17/24 (70.8\%) \\
    \bottomrule
  \end{tabular}
\end{table}

\subsection{Benchmark Validation}
\label{sec:validation}

\paragraph{Judging consistency.} To check whether judging is reliable, we use a fixed seed to sample 5 applications from each of the four domains from the existing results of the 11 models' main configurations, and take two reports from different models for each application, yielding 40 reports and 413 reference bugs. Each report is judged independently three times by GPT-6-Sol and by Claude Opus 5.5 with the same frozen prompt, and once by each of three human annotators. Let $A_i$ and $B_i$ be the sets of reference bug IDs counted as hits by two judges on report $i$. We measure the agreement on hit identities with the micro-averaged Dice coefficient:
\begin{equation}
  D(A,B)=\frac{2\sum_{i=1}^{40}|A_i\cap B_i|}
  {\sum_{i=1}^{40}(|A_i|+|B_i|)}.
\end{equation}

Table~\ref{tab:judge} shows that the Dice between human annotators ranges from 95.24\% to 98.41\%; the average Dice of GPT-6-Sol and Claude Opus 5.5 with each human annotator ranges from 94.57\% to 95.66\% and from 94.45\% to 96.03\%, respectively; and the Dice between the two LLM judges is 92.32\%.

\begin{table}[h]
  \caption{Agreement on the sets of matched reference bugs (micro-averaged Dice). P01--P03 denote the three human annotators; LLM entries report the mean $\pm$ std over three judging runs.}
  \label{tab:judge}
  \centering
  \small
  \begin{tabular}{lc}
    \toprule
    Comparison & Dice (\%) \\
    \midrule
    P01 -- P02 & 95.24 \\
    P01 -- P03 & 96.77 \\
    P02 -- P03 & 98.41 \\
    \midrule
    GPT-6-Sol -- P01 & $95.66 \pm 2.46$ \\
    GPT-6-Sol -- P02 & $95.19 \pm 1.61$ \\
    GPT-6-Sol -- P03 & $94.57 \pm 0.89$ \\
    Claude Opus 5.5 -- P01 & $94.45 \pm 2.21$ \\
    Claude Opus 5.5 -- P02 & $96.03 \pm 2.22$ \\
    Claude Opus 5.5 -- P03 & $94.45 \pm 2.21$ \\
    \midrule
    GPT-6-Sol -- Claude Opus 5.5 & $92.32 \pm 1.42$ \\
    \bottomrule
  \end{tabular}
\end{table}

\paragraph{Case study.} To check whether the agents' hits come from sound testing, we select three discovered reference bugs and compare the agents' testing process with the original reporters' descriptions. Take LibreCAD as an example. In issue \#2913, the original reporter describes: create two layers, draw a rectangle on the first layer, make only the second layer visible, then save and close; after reopening the file and making the first layer visible, the rectangle ``can be neither seen nor selected, although it is still in the file''. Without any hint, Claude Opus 5.5 constructed an almost identical scenario: in a drawing with multiple layers, it hid layer VIS, saved the file under a new name, reopened it, made the layer visible again, and found that the original red line did not reappear. The difference lies in how the problem was confirmed. The original reporter relied on what was visible on screen, while the agent confirmed it with two pieces of readable evidence: first, after selecting all, the status bar counted only 3 entities, showing that the line indeed could not be selected; second, parsing the saved DXF file revealed that the line had been written with an entity-level hidden flag, whereas layer visibility should be recorded only in the layer table.

The other two cases show the same pattern. In TeXstudio, the original reporter (\#4672) found that when two \verb|\ref| commands are on the same line, running Find Usages on the first reference misses that line, and the result becomes correct once they are split onto two lines; GPT-6.2-Sol likewise constructed control documents with ``two references on one line'' and ``one reference per line'', and further found that Replace all still modifies the unlisted reference on that line. In Xarchiver, the original reporter (\#231) ran \verb|--extract-to| while an instance was already running; the archive opened in the existing window, but no files were extracted. The agent ran the same command while a window was open and found that the command returned 0 while the target directory stayed empty, whereas the same command extracted correctly after the window was closed. This bug was found by all 6 runs with hits on this application, spanning 4 models and two reasoning efforts. In all three cases, the agents independently constructed the same triggering scenario as the original reporter and confirmed the anomaly with the same control, indicating that these hits come from genuine testing. The difference is that humans rely mainly on what they see in the interface, whereas agents verify more by reading artifacts, consistent with the capability profile.

%% file: Sections/4_relatedworks.tex
\section{Related Work}
\label{sec:related_work}

\subsection{Bug Discovery by Coding Agents}

A large body of work has studied coding agents~\cite{yang2024sweagent,zhang2024autocoderover,xia2024agentless,wang2025openhands}, together with many associated benchmarks and datasets~\cite{just2014defects4j,widyasari2020bugsinpy,SWERefactorBench_hong2026swerefactorbench}, such as SWE-bench~\cite{swe_bench} and SWT-bench~\cite{mundler2024swtbench}. However, they all share the same setting: the bug has already been discovered and reported to the agent. Recent work removes this assumption and evaluates agents' ability to proactively discover bugs under different levels of hints. SWE-sweep~\cite{SWE_sweep} provides no hints at all and judges fixes with hidden tests; Active-SWE~\cite{Active-swe_li2026active} and TestExplora~\cite{TestExplora_liu2026testexplora} provide, respectively, the scope of files to review or the entry functions to test; PROBE~\cite{PROBE_paina2026probefrontiercodingagents} exposes only the source code to the agent. In the security domain, CyberGym~\cite{CyberGym_wang2026cybergym} and BountyBench~\cite{Bountybench_zhang2026bountybench} also include discovery tasks in which no vulnerability description is given. These works consistently show that discovering bugs is far harder than fixing known ones, and that the difficulty lies not only in localization: in SWEeper-Bench~\cite{SWEeper_yao2026sweeperbenchagentsdiscoverbugs}, for example, agents reach the feature containing the bug in 75.4\% of trajectories, yet identify the faulty behavior in only 50.0\%. Beyond agentic exploration, LLM-based fuzzing offers a complementary route to bug discovery by directly generating inputs that trigger failures~\cite{deng2023titanfuzz,xia2024fuzz4all}. SWE-sweep-GUI likewise focuses on a model's ability to discover bugs, but grants the model access only to the deployed GUI software and its user manual.

\subsection{GUI Software Testing}

Automated GUI testing has been extensively explored, yielding many tools~\cite{choudhary2015automated,mao2016sapienz,su2017stoat,gu2019ape,li2019humanoid,pan2020qtesting,su2021genie} and benchmarked against real-world bugs~\cite{su2021themis}, as well as planning and event-flow modeling for desktop applications~\cite{memon2001hierarchical,memon2007eventflow}. As the computer-use capabilities of LLMs have improved, researchers have begun to apply LLM-based agents to software testing~\cite{liu2024gptdroid,yoon2024droidagent,feng2024adbgpt,ju2024study} and have proposed a series of benchmarks. CATTest~\cite{CATTest_hong-etal-2026-framework}, WebTestBench~\cite{Webtestbench_kong2026webtestbench}, and GBQA~\cite{GBQA_jiang2026gbqa} evaluate agents' bug-finding ability on AI-generated web applications or games. WebTestPilot~\cite{Webtestpilot_teoh2026webtestpilot} evaluates agents on open-source web applications with injected bugs, while GUITestBench~\cite{GUITestBench_gao2026guitester} and GUITestScape~\cite{GUITestScape_chen2026guitestscape} use real historical Android bugs and measure how well agents detect bugs along the path of a given navigation task. Other work has agents execute human-written test cases~\cite{chevrot2025autonomous} to assess their capabilities. In contrast, SWE-sweep-GUI is built on mature, long-evolving real-world desktop software whose bugs come from actual development history; the agent must decide for itself \emph{what to test} and \emph{how to construct scenarios}.

\subsection{Computer-Use Agent Benchmarks}

Many recent studies have explored agents' ability to operate computers through GUIs. Related benchmarks have expanded from the web and mobile platforms~\cite{deng2023mind2web,zhou2024webarena,koh2024visualwebarena,rawles2025androidworld} to real operating systems~\cite{osworld,Windows_agent_arena_bonatti2024windows}, and further toward long-horizon tasks~\cite{yuan2026osworld2,VisualCipherBench_hong2026visualcipherbench}, CAD~\cite{CADWorld_dong2026cadworld}, professional creative and engineering software~\cite{DeskCraft_wang2026deskcraft,FrontierEng_chi2026frontiereng}, scientific software~\cite{Scienceboard_sun2026scienceboard,OSWorld-Science_dai2026osworld}, 3D content creation~\cite{Frontier3DBench_lin2026frontier3dbench}, document and slide creation~\cite{PPTBench_wang2026pptbench}, and broader real-world professional work~\cite{FrontierCowork_jiang2026frontiercowork,WorkflowArena_jiang2026workflowarena}. Many models and frameworks have been developed to strengthen agents' computer-use capabilities, such as CogAgent~\cite{hong2024cogagent}, SeeAct~\cite{zheng2024seeact}, UI-TARS~\cite{qin2025uitars}, and Agent~S~\cite{agashe2025agents}. Most of these computer-use benchmarks specify a task goal, judge completion with pre-written checker scripts, and assume that the software itself is correct. SWE-sweep-GUI uses the same kind of real desktop environments, but specifies no task; instead, it asks the agent to find bugs in the software on its own over a multi-hour session. Whereas computer-use benchmarks evaluate whether an agent can use software well, SWE-sweep-GUI evaluates whether it can find what is wrong with the software.

%% file: Sections/5_conclusion.tex
\section{Conclusion}

We have presented SWE-sweep-GUI, a benchmark for evaluating the long-horizon autonomous testing ability of coding agents on real desktop software. It comprises 110 Linux desktop applications and 2,312 historical bugs; the agent receives only the software and its user manual, and within 6 hours must decide for itself what to test and how to test it, and then submit a bug report. Across 21 configurations of 11 frontier models, even the best-performing system discovers only 13.06\% of the reference bugs, and most find fewer than 5\%. Our incremental-information diagnostic experiments show that revealing the functional area worth testing raises the discovery rate of target bugs only to 25\%, whereas providing the triggering scenario brings it to 92\%. These results indicate that the main bottleneck of current coding agents in autonomous testing lies in designing test scenarios that expose bugs, and that they are also markedly weak at GUI control and visual and audio perception: bugs that require precise GUI operations or can only be observed on screen are discovered at a clearly lower rate than bugs that can be verified by reading artifacts. We hope SWE-sweep-GUI will advance testing agents from ``executing tests'' to ``designing tests''.

%% file: Sections/A_taxonomy.tex
\section{Taxonomy}
\label{app:task_catalog}

Each bug in SWE-sweep-GUI is described along four orthogonal dimensions: the functional contract (what is violated), the symptom (how it manifests), the reproduction path (how it is reproduced), and the capability requirements (what work is needed to discover it).

\subsection{Functional Contract (11 categories, single label)}

Bugs are divided into 11 functional contracts, indicating which kind of user-visible promise the bug violates. Each bug belongs to exactly one category.

\begin{table}[h]
  \caption{Functional contract categories in SWE-sweep-GUI (11 categories).}
  \label{tab:contracts}
  \centering
  \small
  \setlength{\tabcolsep}{4pt}
  \begin{tabularx}{\linewidth}{llXrr}
    \toprule
    Code & Name & Definition and boundaries & Count & \% \\
    \midrule
    F01 & Import & Reading and interpreting external files, text, encodings, and formats; import validation. Wrong results caused by import belong here rather than to Computation. & 217 & 9.4 \\
    \midrule
    F02 & Export & Serialization, export, conversion, printing, and generated SQL/HTML/media; output that cannot be used or loses semantics. & 289 & 12.5 \\
    \midrule
    F03 & Save \& restore & Saving, loading, and reopening application data; backup, restore, and session recovery. & 93 & 4.0 \\
    \midrule
    F04 & Edit \& undo & Editing operations, undo/redo and history, and commit/rollback/cancel of changes to user objects. & 248 & 10.7 \\
    \midrule
    F05 & State sync & Views, models, caches, or preferences out of sync; context and session lifecycle; consistency of selections and settings across transitions. & 340 & 14.7 \\
    \midrule
    F06 & Command targeting & Routing of shortcuts, menus, and actions; focus, selection, drag and drop; commands that are ignored or applied to the wrong target. & 285 & 12.3 \\
    \midrule
    F07 & Display & Rendering, color, layout, visibility; textual, status, and error feedback; audio/video presentation; the displayed result itself is wrong. & 378 & 16.3 \\
    \midrule
    F08 & Search & Searching, matching, filtering, sorting, and navigating to results. & 129 & 5.6 \\
    \midrule
    F09 & Computation & Arithmetic, geometry, signal and data processing, logical results, and domain computations. & 220 & 9.5 \\
    \midrule
    F10 & Protection & Credentials and privacy, permissions, read-only/lock/exclusion protection, and destructive operations that cross an explicit boundary. & 48 & 2.1 \\
    \midrule
    F11 & Stability & Crashes, startup failures, latency, and resource leaks; a fallback when none of the more specific categories above applies. & 65 & 2.8 \\
    \bottomrule
  \end{tabularx}
\end{table}

\subsection{Symptom (9 categories)}

Symptoms capture how a failure manifests; each bug is annotated with 1 to 3 symptoms. Symptoms are orthogonal to functional contracts: the same contract may manifest as different symptoms, and the same symptom may arise from different contracts. This separation lets diagnostic analyses clearly distinguish ``what the software did wrong'' (contract) from ``what the user sees'' (symptom).

\begin{table}[h]
  \caption{Symptom categories in SWE-sweep-GUI (9 categories).}
  \label{tab:symptoms}
  \centering
  \small
  \begin{tabularx}{\linewidth}{llXrr}
    \toprule
    Code & Name & Definition and criteria & Count & \% \\
    \midrule
    S1 & Crash & The software terminates unexpectedly or throws an uncaught exception. & 141 & 6.1 \\
    \midrule
    S2 & Hang & Indefinite hangs, noticeable delays, or resource leaks. & 47 & 2.0 \\
    \midrule
    S3 & Wrong result & Values, content, or results are incorrect. & 637 & 27.6 \\
    \midrule
    S4 & Missing data & Data is extra, lost, or duplicated, including inferred downstream data loss. & 556 & 24.0 \\
    \midrule
    S5 & Stale state & State is stale, inconsistent, or not persisted. & 471 & 20.4 \\
    \midrule
    S6 & Failed action & An operation has no effect or performs the wrong action or targets the wrong object. & 565 & 24.4 \\
    \midrule
    S7 & Rendering glitch & Visual, layout, or audio defects. & 393 & 17.0 \\
    \midrule
    S8 & Misleading message & Status, error, or progress information is missing or misleading. & 349 & 15.1 \\
    \midrule
    S9 & Access breach & An access, privacy, or protection boundary is violated. & 44 & 1.9 \\
    \bottomrule
  \end{tabularx}
\end{table}

\subsection{Reproduction Path (4 categories, single label)}

The reproduction path captures how the reference report triggers and confirms the bug. It reflects both the tools a tester needs and the demands placed on coding agents.

\begin{table}[h]
  \caption{Reproduction path categories in SWE-sweep-GUI (4 categories).}
  \label{tab:repr_paths}
  \centering
  \small
  \begin{tabularx}{\linewidth}{llXrr}
    \toprule
    Code & Name & Definition & Count & \% \\
    \midrule
    M\_GUI & GUI only & Triggered and confirmed only through visible GUI input (mouse, keyboard, menus), with no substantive non-GUI path. & 763 & 33.0 \\
    \midrule
    M\_MIXED & GUI + script & Meaningful GUI input combined with meaningful CLI/API, bridge, file, or process verification within the same demonstrated test. & 951 & 41.1 \\
    \midrule
    M\_BRIDGE & Scripted GUI & The substantive path triggers the bug by programmatically invoking widget handlers or component methods. & 208 & 9.0 \\
    \midrule
    M\_CLI\_API & CLI only & The command line, a library/API, or a scripting component is the substantive trigger or verification path. & 390 & 16.9 \\
    \bottomrule
  \end{tabularx}
\end{table}

\subsection{Capability Requirements (7 capabilities, judged independently)}

Capability requirements describe the testing work needed to discover and confirm a reference bug. The seven capabilities are independent of one another, and each bug may require any combination of them. This dimension supports diagnosing why some bugs are easier to find, by relating each capability to the discovery rate of the bugs that require it.

\begin{table}[h]
  \caption{Capability requirement categories in SWE-sweep-GUI (7 capabilities).}
  \label{tab:capabilities}
  \centering
  \small
  \setlength{\tabcolsep}{2pt}
  \begin{tabularx}{\linewidth}{llXrr}
    \toprule
    Code & Name & Definition and boundaries & Count & \% \\
    \midrule
    B & Input design & Designing targeted inputs, controls, or runtime environments to trigger or contrast the bug. Includes boundary and special values, malformed files, scale comparisons, discriminating parameter combinations, and required plugins/services/permissions. & 1862 & 80.5 \\
    \midrule
    S & State tracking & Establishing and checking logical state across multiple operations, views, or sessions. Includes undo/redo, cancellation and rollback, document switching, cross-session recovery, and history-dependent results. & 775 & 33.5 \\
    \midrule
    G & GUI control & Precisely controlling targets, focus, selection, drag and drop, or interaction modes in the real GUI. Includes precise selection and dragging, shortcuts under a specific focus, modal/edit-mode control, and ambiguous targets. & 567 & 24.5 \\
    \midrule
    V & Visual and audio perception & Judging whether something is wrong from rendered visuals, spatial relations, or sound. Includes missing or misplaced graphics, color, occlusion, clipping, and audio distortion. & 532 & 23.0 \\
    \midrule
    A & Data verification & Independently checking generated, stored, or transmitted data and file state. Includes parsing exports, inspecting database records or serialized structures, file existence/modification, and clipboard contents. & 1126 & 48.7 \\
    \midrule
    T & Timing and performance & Controlling or observing timing, asynchronous ordering, latency, and resource usage. Includes races, callbacks, cancelling in-progress operations, response latency, and memory/CPU growth. & 161 & 7.0 \\
    \midrule
    D & Domain reasoning & Applying non-generic professional rules to derive test conditions or expected results. Includes SQL generated-column rules, unit constraints, CAD geometry, signal processing, and scientific formats. & 733 & 31.7 \\
    \bottomrule
  \end{tabularx}
\end{table}

\subsection{Taxonomy Examples}

The following three real bugs illustrate how the taxonomy is applied.

\paragraph{Example 1: Gnumeric hyperlink click edits the wrong cell.}
\begin{itemize}
  \item \textbf{Title}: Clicking a hyperlink quickly edits the wrong cell.
  \item \textbf{Functional contract}: F06 (Command targeting). Consecutive operations are routed to the wrong target.
  \item \textbf{Symptom}: S6 (Failed action) and S3 (Wrong result). Input is committed to the wrong cell, producing unexpected content.
  \item \textbf{Reproduction path}: M\_MIXED (GUI + script). Triggered through GUI clicks and typing, then checking the contents of the exported file.
  \item \textbf{Capability requirement}: B (Input design), S (State tracking), G (GUI control), A (Data verification), and T (Timing and performance). Constructing hyperlink input, tracking editing state, controlling click targets and timing intervals, and verifying the saved result.
\end{itemize}

\paragraph{Example 2: SasView loses saved constraints.}
\begin{itemize}
  \item \textbf{Title}: Polydispersity constraints are lost after saving and reopening a project.
  \item \textbf{Functional contract}: F03 (Save \& restore). User data is lost across saving and reloading.
  \item \textbf{Symptom}: S4 (Missing data) and S5 (Stale state). The saved constraints and their UI state are not restored.
  \item \textbf{Reproduction path}: M\_MIXED (GUI + script). Data is entered through the GUI, and the file contents are verified with a script.
  \item \textbf{Capability requirement}: S (State tracking), V (Visual and audio perception), and A (Data verification). Tracking constraint state across sessions, identifying changes in UI indicators, and inspecting the serialized file.
\end{itemize}

\paragraph{Example 3: KLayout region growth stops at certain tips.}
\begin{itemize}
  \item \textbf{Title}: A region geometry operation stops growing in certain tip cases.
  \item \textbf{Functional contract}: F09 (Computation). The computed result is wrong.
  \item \textbf{Symptom}: S3 (Wrong result). The geometric result does not match the mathematical expectation.
  \item \textbf{Reproduction path}: M\_CLI\_API (CLI only). The computation engine is called through the scripting API.
  \item \textbf{Capability requirement}: D (Domain reasoning) and B (Input design). Understanding CAD geometry edge cases and designing parameters that trigger them.
\end{itemize}

%% file: Sections/B_benchmark_statistics.tex
\section{Benchmark Statistics}
\label{app:benchmark_stats}

This appendix lists the software and reference bugs in each domain of SWE-sweep-GUI. The benchmark comprises a total of 110 applications and 2,312 reference bugs.

\subsection{Domain Overview}

\begin{table}[H]
  \caption{Number of applications and reference bugs per domain. The median number of bugs per application is given, along with the minimum and maximum values.}
  \label{tab:domain_stats}
  \centering
  \footnotesize
  \begin{tabularx}{\linewidth}{lrrrX}
    \toprule
    Domain & \#Apps & \#Bugs & Median & Range (min--max) \\
    \midrule
    Engineering \& scientific computing & 26 & 555 & 22 & 8--40 \\
    Graphics \& multimedia & 28 & 505 & 17.5 & 4--45 \\
    Office \& documents & 28 & 736 & 25 & 8--119 \\
    System \& data management & 28 & 516 & 18 & 6--34 \\
    \midrule
    Total & 110 & 2,312 & 21 & 4--119 \\
    \bottomrule
  \end{tabularx}
\end{table}

\subsection{Engineering \& Scientific Computing}

This domain comprises 26 applications and 555 reference bugs. Applications are listed in descending order by number of reference bugs.

\begin{table}[H]
  \caption{Applications and reference bugs in the engineering and scientific computing domain.}
  \label{tab:apps_eng}
  \centering
  \footnotesize
  \begin{tabular}{lr@{\hspace{14pt}}lr@{\hspace{14pt}}lr}
    \toprule
    Application & \#Bugs & Application & \#Bugs & Application & \#Bugs \\
    \midrule
    ParaView & 40 & Spyder & 26 & OpenModelica & 16 \\
    SasView & 32 & 3D Slicer & 25 & KLayout & 15 \\
    ImageJ & 30 & napari & 24 & Qalculate Qt & 15 \\
    LibreCAD & 29 & Orange & 23 & PulseView & 11 \\
    Logisim Evolution & 29 & Gephi & 21 & Gerbv & 10 \\
    wxMaxima & 28 & OpenJUMP & 21 & OpenBoardView & 8 \\
    ilastik & 28 & OpenSCAD & 21 & OpenVSP & 8 \\
    MeshLab & 28 & GTKWave & 17 & QuPath & 8 \\
    Fritzing & 26 & CQ-editor & 16 &  &  \\
    \bottomrule
  \end{tabular}
\end{table}

\subsection{Graphics \& Multimedia}

This domain comprises 28 applications and 505 reference bugs. Applications are listed in descending order by number of reference bugs.

\begin{table}[H]
  \caption{Applications and reference bugs in the graphics and multimedia domain.}
  \label{tab:apps_med}
  \centering
  \footnotesize
  \begin{tabular}{lr@{\hspace{14pt}}lr@{\hspace{14pt}}lr}
    \toprule
    Application & \#Bugs & Application & \#Bugs & Application & \#Bugs \\
    \midrule
    LMMS & 45 & Pitivi & 20 & Natron & 12 \\
    MyPaint & 37 & Pencil2D & 19 & SimpleScreenRecorder & 10 \\
    LosslessCut & 32 & Godot Engine & 18 & Luminance HDR & 9 \\
    Shotcut & 30 & nomacs & 18 & Qtractor & 9 \\
    darktable & 25 & MilkyTracker & 17 & Tiled & 9 \\
    Pixelorama & 23 & HandBrake & 16 & VCV Rack Free & 8 \\
    qView & 21 & Bespoke Synth & 15 & Carla & 5 \\
    Clementine & 21 & OpenShot & 15 & RawTherapee & 4 \\
    Hydrogen & 21 & LibreSprite & 13 &  &  \\
    MusE Sequencer & 20 & Synfig & 13 &  &  \\
    \bottomrule
  \end{tabular}
\end{table}

\subsection{Office \& Documents}

This domain comprises 28 applications and 736 reference bugs. Applications are listed in descending order by number of reference bugs.

\begin{table}[H]
  \caption{Applications and reference bugs in the office and documents domain.}
  \label{tab:apps_off}
  \centering
  \footnotesize
  \begin{tabular}{lr@{\hspace{14pt}}lr@{\hspace{14pt}}lr}
    \toprule
    Application & \#Bugs & Application & \#Bugs & Application & \#Bugs \\
    \midrule
    Gnumeric & 119 & GanttProject & 29 & Geany & 17 \\
    Logseq & 34 & gImageReader & 28 & QOwnNotes & 17 \\
    JabRef & 32 & Poedit & 28 & Sigil & 14 \\
    KOReader & 31 & AppFlowy & 25 & Sioyek & 12 \\
    Thorium Reader & 30 & TeXworks & 25 & NAPS2 & 11 \\
    FocusWriter & 30 & Zotero & 24 & Mousepad & 10 \\
    MarkText & 30 & Lite XL & 22 & PDF Arranger & 10 \\
    novelWriter & 30 & Xournal++ & 22 & FeatherPad & 8 \\
    TeXstudio & 30 & Scribus & 20 &  &  \\
    Zettlr & 30 & ReText & 18 &  &  \\
    \bottomrule
  \end{tabular}
\end{table}

\subsection{System \& Data Management}

This domain comprises 28 applications and 516 reference bugs. Applications are listed in descending order by number of reference bugs.

\begin{table}[H]
  \caption{Applications and reference bugs in the system and data management domain.}
  \label{tab:apps_sys}
  \centering
  \footnotesize
  \begin{tabular}{lr@{\hspace{14pt}}lr@{\hspace{14pt}}lr}
    \toprule
    Application & \#Bugs & Application & \#Bugs & Application & \#Bugs \\
    \midrule
    Antares SQL & 34 & Git Cola & 21 & FSearch & 10 \\
    BleachBit & 32 & QDirStat & 21 & Password Safe & 10 \\
    SQLectron & 32 & Sunflower & 21 & Xarchiver & 9 \\
    DB Browser for SQLite & 31 & Catfish & 20 & CopyQ & 8 \\
    Nemo & 31 & Back In Time & 16 & SiriKali & 8 \\
    Beekeeper Studio Community & 29 & KeePassXC & 16 & Timeshift & 8 \\
    Double Commander & 29 & pgModeler Community & 16 & AuthPass & 6 \\
    Diodon & 23 & Caja & 14 & Thunar & 6 \\
    Xfce Task Manager & 23 & dupeGuru & 10 &  &  \\
    Czkawka & 22 & Engrampa & 10 &  &  \\
    \bottomrule
  \end{tabular}
\end{table}

%% file: Sections/C_report_volume.tex
\section{Report Volume and Unmatched Entries}
\label{app:report_volume}

As defined in Section~\ref{sec:protocol}, SWE-sweep-GUI scores agents only against the confirmed reference bug set $G_a$: each matched reference contributes to $K_a$, the denominator $\sum_a |G_a|$ is fixed at 2,312, and entries outside the reference set are neither rewarded nor penalized. This design follows SWE-sweep~\cite{SWE_sweep} and PROBE~\cite{PROBE_paina2026probefrontiercodingagents}---where PROBE likewise evaluates free-text bug reports via LLM matching against a partial historical reference set without hidden execution tests---both treating curated historical bugs as a confirmed subset rather than an exhaustive inventory of all defects. For transparency, this appendix reports the report volume of every evaluated configuration, and uses report truncation ($\mathrm{DR}@k$) and consistency analyses to examine the relationship between unmatched entries and our main conclusions.

\subsection{Report Volume Across Configurations}

We parse every submitted report and count its bug entries using the individual bug entries as the unit. Across all 2,310 runs of the 21 configurations, agents submit 22,035 entries in total, while 333 runs (14.42\%) contain no entry at all. Table~\ref{tab:volume} lists, alongside the main score from Table~\ref{tab:main}, each configuration's total entry count $N$, number of tasks with at least one submitted entry, reference hits $K$, discovery rate DR, and median testing duration.

\begin{table}[H]
  \caption{Report volume alongside the main score across all 21 configurations. $N$ is the total number of bug entries in the submitted reports; ``Tasks'' counts runs that submitted at least one entry; ``Med.\ h'' is the median testing duration per task in hours.}
  \label{tab:volume}
  \centering
  \footnotesize
  \setlength{\tabcolsep}{6pt}
  \begin{tabular}{@{}llrrrrr@{}}
    \toprule
    Model & Effort & Entries $N$ & Tasks & $K$ & DR (\%) & Med.\ h \\
    \midrule
    GPT-6.2-Astra & max & 5,150 & 110 & 302 & 13.06 & 2.39 \\
    GPT-6.2-Sol & max & 4,225 & 110 & 253 & 10.94 & 5.94 \\
    GPT-6.2-Astra & high & 2,588 & 110 & 193 & 8.35 & 0.41 \\
    Claude Opus 5.5 & max & 1,137 & 110 & 176 & 7.61 & 5.22 \\
    Claude Opus 5.5 & high & 942 & 109 & 130 & 5.62 & 4.70 \\
    GPT-6.2-Sol & high & 1,435 & 110 & 124 & 5.36 & 0.57 \\
    Claude Sonnet 5.5 & max & 651 & 110 & 110 & 4.76 & 5.60 \\
    Kimi K3.1 Pro & max & 954 & 110 & 83 & 3.59 & 5.61 \\
    Tencent HY4 & high & 613 & 108 & 75 & 3.24 & 5.39 \\
    DeepSeek-V4.1-Flash-1017 & max & 469 & 108 & 60 & 2.60 & 5.38 \\
    Claude Opus 5.5 & low & 540 & 108 & 60 & 2.60 & 1.24 \\
    GPT-6.2-Astra & low & 680 & 110 & 57 & 2.47 & 0.07 \\
    GPT-6.2-Sol & low & 567 & 110 & 57 & 2.47 & 0.13 \\
    Claude Sonnet 5.5 & high & 328 & 103 & 52 & 2.25 & 2.15 \\
    Qwen4 Max & xhigh & 662 & 108 & 49 & 2.12 & 2.99 \\
    Doubao-Seed-Evolving-1105 & high & 442 & 102 & 37 & 1.60 & 5.30 \\
    GPT-6-Luna & max & 288 & 68 & 25 & 1.08 & 5.93 \\
    GLM 5.3 Flash & max & 271 & 94 & 23 & 0.99 & 5.77 \\
    Claude Sonnet 5.5 & low & 65 & 52 & 14 & 0.61 & 0.05 \\
    GPT-6-Luna & high & 23 & 22 & 4 & 0.17 & 1.98 \\
    GPT-6-Luna & low & 5 & 5 & 1 & 0.04 & 0.05 \\
    \midrule
    Sum & & 22,035 & & 1,885 & & \\
    \bottomrule
  \end{tabular}
\end{table}

Table~\ref{tab:volume} shows substantial variation in reporting granularity across systems. At the same reasoning effort, total entries range from 271 (GLM 5.3 Flash, max) to 5,150 (GPT-6.2-Astra, max), reflecting different reporting styles: some systems record each verified anomaly as a separate entry while continuously exploring, whereas others submit a shorter, more selective list. Entry volume is not simply dictated by the harness---GPT-6-Luna runs in Codex CLI yet submits far fewer entries than Claude Opus 5.5 in Claude Code---nor is it the result of mechanical padding, as 333 of all 2,310 runs (14.42\%) submit no entry at all.

\subsection{Relationship Between Unmatched Entries and Main Conclusions}

\paragraph{Ranking stability under report truncation ($\mathrm{DR}@k$).}
To test directly whether leading rankings rely on long entry lists, we truncate each application's report in submission order to its first $k$ entries using the per-reference entry results for all 11 main configurations. Table~\ref{tab:dr_at_k} reports $\mathrm{DR}@20$, $\mathrm{DR}@|G_a|$ (capping each app at its own reference bug count, median 21), and $\mathrm{DR}@30$, alongside the full-report discovery rate ($\mathrm{DR}@\text{all}$) from Table~\ref{tab:main}. GPT-6.2-Astra stays first at every cutoff; at $\mathrm{DR}@20$ the top-5 set is unchanged and $\rho = 0.991$; at $\mathrm{DR}@|G_a|$ and $\mathrm{DR}@30$ all 11 main configurations keep their exact order ($\rho = 1.000$). Moreover, 67.5\% (204/302) of GPT-6.2-Astra's hits occur in the first half of its reports (yielding 188 hits in the first 20 entries vs.\ 139.2 on average for 20 random entries per app), confirming that hits concentrate in early findings rather than tail padding.

\begin{table}[H]
  \caption{Discovery rate (\%) of the 11 main configurations when each application's report is truncated in submission order to its first $k$ entries.}
  \label{tab:dr_at_k}
  \centering
  \footnotesize
  \setlength{\tabcolsep}{7pt}
  \begin{tabular}{@{}llrrrr@{}}
    \toprule
    Model & Effort & $\mathrm{DR}@20$ & $\mathrm{DR}@|G_a|$ & $\mathrm{DR}@30$ & $\mathrm{DR}@\text{all}$ \\
    \midrule
    GPT-6.2-Astra & max & \textbf{8.13} & \textbf{9.08} & \textbf{10.08} & \textbf{13.06} \\
    GPT-6.2-Sol & max & 6.44 & 6.92 & 7.92 & 10.94 \\
    Claude Opus 5.5 & max & 6.62 & 6.57 & 6.88 & 7.61 \\
    Claude Sonnet 5.5 & max & 4.71 & 4.67 & 4.71 & 4.76 \\
    Kimi K3.1 Pro & max & 3.42 & 3.33 & 3.46 & 3.59 \\
    Tencent HY4 & high & 3.16 & 3.16 & 3.16 & 3.24 \\
    DeepSeek-V4.1-Flash-1017 & max & 2.51 & 2.51 & 2.51 & 2.60 \\
    Qwen4 Max & xhigh & 2.08 & 2.08 & 2.08 & 2.12 \\
    Doubao-Seed-Evolving-1105 & high & 1.56 & 1.56 & 1.56 & 1.60 \\
    GPT-6-Luna & max & 1.08 & 1.08 & 1.08 & 1.08 \\
    GLM 5.3 Flash & max & 0.99 & 0.99 & 0.99 & 0.99 \\
    \midrule
    Spearman $\rho$ vs.\ Table~\ref{tab:main} & & 0.991 & 1.000 & 1.000 & 1.000 \\
    \bottomrule
  \end{tabular}
\end{table}

In addition, the following evidence further confirms that our main conclusions and diagnostic analyses do not depend on differences in report volume across configurations:

\begin{enumerate}[leftmargin=1.8em]
  \item \textbf{Core benchmark difficulty is unaffected.} Even when all 22,035 entries across all 21 configurations are pooled, their union recovers only about 22\% of the 2,312 confirmed reference bugs, and 7 applications remain at zero hits across every configuration. The central finding that long-horizon autonomous GUI testing is far from saturated holds regardless of how many entries individual models write.
  \item \textbf{Leading discovery is not driven by spending more time generating text.} Within the max-effort tier, the top configuration GPT-6.2-Astra achieves 302 hits (13.06\% DR) in a median of 2.39 hours, roughly half the 5.2 to 5.9 hours spent by most lower-ranked systems. Likewise, GPT-6.2-Astra at high effort reaches 8.35\% DR in a median of 0.41 hours, surpassing configurations that run for over 5 hours. Under strict matching rules, sustained and targeted exploration rather than verbose reporting drives hits.
  \item \textbf{Behavioral and capability patterns hold consistently across reporting styles.} The diagnostic findings in Section~\ref{sec:analysis} are shared by both high-volume and concise systems. Both high-volume GPT-6.2-Astra/Sol and concise Claude Opus/Sonnet 5.5 achieve their highest discovery rates in system and data management and exhibit similar capability profiles (relatively strong on data verification, weaker on GUI control and visual and audio perception). In particular, both GPT-6.2-Astra and Claude Opus 5.5 show a steep jump in the information-ladder ablation (C0 $\rightarrow$ C1 $\rightarrow$ C2) scored by discovery rate on 24 fixed target bugs. Judge consistency (Section~\ref{sec:validation}) likewise compares matched reference sets on identical reports and is independent of report volume.
\end{enumerate}